\documentclass[conference,compsoc]{IEEEtran}
\usepackage{amsmath}
\usepackage{amsfonts}
\usepackage{algpseudocode}
\usepackage{framed}
\usepackage[nocompress]{cite}
\usepackage[hidelinks]{hyperref}

\newtheorem{theorem}{Theorem}[section]
\newtheorem{lemma}[theorem]{Lemma}
\newtheorem{proposition}[theorem]{Proposition}

\newtheorem{definition}[theorem]{Definition}

\newenvironment{proof}[1][\IEEEproofname]
  {\begin{IEEEproof}[#1]}{\end{IEEEproof}}

\newenvironment{statementframe}
  {\setlength{\FrameRule}{0.4pt}%
   \setlength{\FrameSep}{5pt}%
   \MakeFramed{\advance\hsize-\width
     \let\savedframesloppy\sloppy
     \let\sloppy\relax
     \FrameRestore
     \let\sloppy\savedframesloppy}}
  {\endMakeFramed}
\newcommand{\framestatement}[1]{%
  \AddToHook{env/#1/before}{\begin{statementframe}}%
  \AddToHook{env/#1/after}{\end{statementframe}}}
\framestatement{theorem}
\framestatement{lemma}
\framestatement{proposition}
\framestatement{corollary}
\framestatement{claim}
\framestatement{definition}
\framestatement{remark}
\framestatement{example}
\newenvironment{highlightblock}
  {\begin{statementframe}}{\end{statementframe}}

\newcommand{\protocoltitle}[3]{%
  \refstepcounter{#1}%
  \noindent\textbf{#2~\csname the#1\endcsname}\ #3\par
  \kern2pt\hrule height0.4pt\kern2pt}
\newenvironment{framedprotocol}
  {\noindent\begin{minipage}{\linewidth}%
   \hrule height0.8pt\kern2pt}
  {\par\kern2pt\hrule height0.4pt\end{minipage}}

\newcommand{\BB}{\mathsf{BB}}

\newcommand{\Recover}{\mathsf{Recover}}

\newcommand{\HH}{\mathcal H}

\algnewcommand{\algorithmicupon}{\textbf{upon}}
\algdef{SE}[EVENT]{Upon}{EndUpon}[1]{\algorithmicupon\ #1}{\algorithmicend\ \algorithmicupon}

\newcommand{\deliver}{\mathsf{deliver}}
\newcommand{\submit}{\mathsf{submit}}

\newcommand{\Lat}{\mathrm{Lat}}
\newcommand{\Comm}{\mathrm{Comm}}

\title{Asymptotically Round- and Communication-Optimal Byzantine Broadcast under a Dishonest Majority from a New Extension Protocol}
\author{%
  \IEEEauthorblockN{Pierre Civit}
  \IEEEauthorblockA{EPFL\\Lausanne, Switzerland}
  \and
  \IEEEauthorblockN{Grigorii Emdin}
  \IEEEauthorblockA{EPFL\\Lausanne, Switzerland}
  \and
  \IEEEauthorblockN{Rachid Guerraoui}
  \IEEEauthorblockA{EPFL\\Lausanne, Switzerland}
}
\hypersetup{pdftitle={Asymptotically Round- and Communication-Optimal Byzantine Broadcast under a Dishonest Majority from a New Extension Protocol},pdfauthor={Pierre Civit, Grigorii Emdin, Rachid Guerraoui},pdfsubject={},pdfkeywords={}}

\begin{document}
\maketitle
\begin{abstract}
Byzantine Broadcast (BB) enables $n$ mutually distrustful processes to agree on the same $L$-bit input of a designated source, despite up to $t>0$ Byzantine failures. It is one of the most fundamental primitives in secure distributed computing. Its parallel composition can solve any one-shot distributed task without additional overhead, while its multi-shot variants underpin atomic broadcast and state-machine replication. With privacy requirements, BB also serves as a core building block for secure multi-party computation (MPC).
BB inherently requires $\Omega(nL)$ bits of communication, as each process must receive the source's input. Yet, all existing protocols matching this lower bound (for sufficiently large $L$) incur a linear $\Omega(t)$ round complexity. 

We present an extension protocol for Byzantine broadcast under a dishonest majority, transforming short-input broadcast into long-input broadcast while preserving both asymptotic round and asymptotic communication complexity. 
For broadcasting an $L$-bit message, our construction tolerates $t<(1-\epsilon)n$ Byzantine processes, for any constant $\epsilon>0$, incurs only $O(nL+n^2\kappa)$ additional communication, and increases the round complexity of the underlying protocols by at most a constant factor, where $\kappa$ is the security parameter.
Applied to state-of-the-art Las Vegas and Monte Carlo protocols, our extension yields the first BB algorithms that simultaneously achieve asymptotically optimal communication complexity (for sufficiently large $L$) and round complexity: constant expected rounds in the Las Vegas setting and $\Theta(\kappa)$ worst-case rounds in the Monte Carlo setting.
\end{abstract}

\section{Introduction}
\label{sec:introduction}

Byzantine broadcast ($\BB$) is one of the most fundamental
problems in distributed computing, originally introduced
in the pioneering works of Pease, Shostak, and
Lamport~\cite{pease1980reaching, lamport1982byzantine}.
The problem requires $n$ mutually distrustful processes
to agree on the input of a designated source, despite
up to $t$ Byzantine processes that may deviate arbitrarily
from the prescribed protocol.
All honest processes must eventually deliver the same
value, which must equal the source's input whenever
the source is honest.

The original BB protocol~\cite{pease1980reaching} relies on Exponential Information Gathering and has exponential complexity. Shortly thereafter, Dolev and Strong~\cite{dolev1983authenticated} proposed the first polynomial-time authenticated BB protocol in the synchronous model, where messages sent by honest processes are delivered within a known time bound.
Their construction achieves broadcast with cubic $\Theta(n^3\kappa )$ communication and $t+1$ rounds
for any $t<n$, which is necessary, even against crash failures only~\cite{aguilera1999simple}.

Subsequent work improved various aspects of BB, including latency and communication complexity. Deterministic advances include protocols with subcubic communication complexity~\cite{efron2026broadcast} and early-stopping termination~\cite{deligios2025early}. Randomization circumvents the linear lower bound on round complexity~\cite{aguilera1999simple}. Monte Carlo protocols~\cite{chan2020sublinear,blum2023communication,tsimos2022gossiping,alexandru2025sublinear} achieve a fixed sublinear number of rounds, proportional to the security parameter, with overwhelming success probability; this dependence is necessary~\cite{chor1985simple}. Las Vegas protocols~\cite{wan2020expected}, in contrast, achieve constant expected round complexity. However, these protocols are not optimized for long inputs and typically incur  $\omega(nL)$ bits of communication, which is asymptotically suboptimal for sufficiently large $L$.  
This motivates the study of \emph{extension protocols},
which aim to overcome these inefficiencies by extending
short-input BB protocols to long inputs while preserving
their communication and round complexity.

\paragraph{\textbf{Existing extensions}}
In the honest-majority regime ($t<n/2$), efficient extensions and frameworks for long-input agreement are available~\cite{ganesh2016broadcast,nayak2020improved,adaDare}. These typically follow the \emph{Disperse-Agree-Retrieve} (DARE) paradigm, consisting of three steps: (i) Disperse: one or more candidate values $M$ are disseminated so that at least one honest process obtains each dispersed value; (ii) Agree: processes agree on a commitment $c$ to a dispersed value; and (iii) Retrieve: processes reconstruct the preimage $M$ of the agreed-upon commitment using erasure coding and the associated proofs.
Under honest majority, candidate commitments can be backed by sufficiently many acknowledgments to guarantee that at least one honest process has obtained the corresponding preimage, ensuring its subsequent retrieval. Under dishonest majority, however, such a guarantee cannot be established through acknowledgments alone: agreeing on a commitment does not necessarily imply that its preimage has been dispersed. Processes must therefore additionally agree on whether dispersal succeeded, and hence whether the preimage can be retrieved.

This is the approach taken by Nayak et al.~\cite{nayak2020improved}, building upon and improving earlier constructions~\cite{ganesh2016broadcast,ganesh2021optimal,chongchitmate2018information}. However, their extension relies on a Dolev–Strong-style structure that incurs linear round complexity. Consequently, it does not preserve the sublinear latency of the underlying short-input protocols~\cite{wan2020expected,blum2023communication}.

More recent works claim round-preserving extension protocols
\cite{alhaddad2025efficient,collins2025}.
Both follow the DARE paradigm.
However, we identify a flaw in the proposed generic transformations.
In particular, they rely on augmenting the underlying BB protocol
with a predicate $Q$, which ``accepts'' a commitment $c$ only if
the process has previously received a matching preimage from
the source.
This predicate is local: different honest processes may evaluate
it differently at the same time.
Consequently, one cannot simply equip an arbitrary BB protocol
with such a predicate while preserving its correctness guarantees.
We discuss this issue in detail
in Section~\ref{sec:prior}.

This raises the following natural question:
\begin{highlightblock}
Can short-input Byzantine broadcast be extended to long inputs
under a dishonest majority while preserving its communication
and round complexity?
\end{highlightblock}

\paragraph{\textbf{Our contribution}}
We answer this question affirmatively for a class of BB protocols
satisfying a natural property that we call
\emph{positive compatibility}.
Our compiler uses one short-input BB invocation and one
positive-compatible binary BB invocation.

\begin{theorem}[Informal]
\label{thm:intro-informal}
Let $t<(1-\epsilon)n$, for some constant $\epsilon>0$.
Given a $\kappa$-bit BB protocol $\Pi_\kappa$ and a
positive-compatible binary BB protocol $\Pi_1$,
there exists an $L$-bit BB protocol with communication
\[
    \Comm(\Pi_\kappa)+\Comm(\Pi_1)
    +O(nL+n^2\kappa)
\]
and latency
\[
    O(\Lat(\Pi_\kappa)+\Lat(\Pi_1)) \, .
\]
\end{theorem}

The $O(nL+n^2\kappa)$ overhead is asymptotically optimal
for sufficiently long messages, namely $L=\Omega(n\kappa)$.
Indeed, every honest process must learn the $L$-bit
input of an honest source, requiring $\Omega(nL)$
communication.

See Table~\ref{tab:bb-comparison} for a comparison with existing protocols.

\begin{table}[htbp]
\centering
\caption{Comparison of $L$-bit Byzantine broadcast
protocols under a dishonest majority.}
\label{tab:bb-comparison}

\begin{tabular}{@{}l c l@{}}
\hline
\textbf{Protocol}
& \textbf{Latency}
& \textbf{Communication} \\
\hline
\multicolumn{3}{c}{\emph{Deterministic}} \\
\hline
\cite{efron2026broadcast}
& $O(t+1)$
& $\widetilde O(n^2\kappa L)$ \\
\cite{nayak2020improved} + \cite{efron2026broadcast}
& $O(t+1)$
& $\widetilde O(nL+n^2\kappa^2+n^3)$ \\
Our + \cite{efron2026broadcast}
& $O(t+1)$
& $\widetilde O(nL+n^2\kappa^2)$ \\
\hline
\multicolumn{3}{c}{\emph{Monte Carlo}} \\
\hline
\cite{chan2020sublinear}
& $O(\kappa)$
& $\widetilde O(n^2\kappa^2 L)$ \\
\cite{nayak2020improved} + \cite{chan2020sublinear}
& $O(t+\kappa)$
& $\widetilde O(nL+n^2\kappa^3+n^3)$ \\
Our + \cite{chan2020sublinear}
& $O(\kappa)$
& $\widetilde O(nL+n^2\kappa^3)$ \\
\cite{blum2023communication}
& $O(\kappa\log n)$
& $\widetilde O(n\kappa^4 L)$ \\
\cite{nayak2020improved} + \cite{blum2023communication}
& $O(t+\kappa\log n)$
& $\widetilde O(nL+n\kappa^5+n^3)$ \\
Our + \cite{blum2023communication}
& $O(\kappa\log n)$
& $\widetilde O(nL+n\kappa^5+n^2\kappa)$ \\
\hline
\multicolumn{3}{c}{\emph{Las Vegas}} \\
\hline
\cite{wan2020expected}
& $O(1)$
& $\widetilde O(n^4\kappa L)$ \\
\cite{nayak2020improved} + \cite{wan2020expected}
& $O(t+1)$
& $\widetilde O(nL+n^4\kappa^2)$ \\
Our + \cite{wan2020expected}
& $O(1)$
& $\widetilde O(nL+n^4\kappa^2)$ \\
\hline
\end{tabular}

\end{table}

\paragraph{\textbf{Positive compatibility}}
Our compiler requires an additional property of the
underlying BB protocol, which we call \emph{positive
compatibility}.
Informally, positive compatibility requires that an honest
process cannot send a message supporting a particular value
without having previously received evidence supporting that
value, unless it is the source broadcasting its own input.
Similarly, an honest process cannot decide a non-default value
without corresponding evidence.
This captures the natural intuition that honest processes
cannot create value-dependent information from nothing.
We expect many classical and state-of-the-art BB protocols
to satisfy this property.
In Appendix~\ref{sec:instantiations}, we verify it for
concrete protocols.

\section{Prior Work}
\label{sec:prior}

\subsection{BB in Dishonest Majority}
\label{sec:prior-bb}

\paragraph{\textbf{Deterministic protocols}}
Dolev and Strong~\cite{dolev1983authenticated} give an
optimal worst-case round bound of $t+1$ for authenticated
BB with $t<n$.
With explicitly represented signature chains, the standard
bounded-forwarding implementation has communication
$O(n^2t\kappa)$ for short inputs, which is cubic in $n$
when $t=\Theta(n)$.
Recently, Efron, Komatovic, and Ren~\cite{efron2026broadcast}
reported a deterministic protocol with $O(n^2\kappa\log^4 n)$ communication and $O(t)$ rounds.
This improves the communication to near-quadratic in $n$
while retaining linear worst-case latency.
A complementary line studies early termination:
Deligios, Klasovita, and Liu-Zhang~\cite{deligios2025early}
achieve $O(f+1)$ rounds for a constant honest fraction,
where $f\leq t$ is the actual number of corruptions,
under adaptive corruption.

\paragraph{\textbf{Las Vegas protocols}}
Wan et al.~\cite{wan2020expected} achieve expected
$O\left(\left(\frac{n}{n-t}\right)^2\right)$ rounds
against a weakly adaptive adversary, assuming trusted
setup and bilinear-group assumptions.
Thus, their expected latency is constant when a constant
fraction of processes remains honest.
Their static-adversary construction has expected
communication complexity $\widetilde O(n^4\kappa)$.
The protocol is Las Vegas: safety is unconditional in the
ideal-authentication model, while instantiating real
cryptographic primitives introduces the usual negligible
failure probability.
The constant-honest-fraction restriction is consistent with
the randomized $\Omega(n/(n-t))$ round lower bound of
Garay et al.~\cite{garay2007round}.

Strongly adaptive corruption can also be tolerated under
additional assumptions.
Wan et al.~\cite{wan2020round} achieve high-probability
$O(\epsilon^{-2}\operatorname{polylog}\kappa)$ latency
using time-lock puzzles and bilinear-group assumptions.
Subsequently, Srinivasan et al.~\cite{srinivasan2023transparent}
present a round- and communication-preserving compiler
from weakly to strongly adaptive BB, yielding
expected-constant-round broadcast under their
batchable time-lock-puzzle assumptions.

\paragraph{\textbf{Monte Carlo protocols}}
Chan, Pass, and Shi~\cite{chan2020sublinear} achieve
$O\left(\epsilon^{-1}\log\frac{1}{\delta}\right)$
worst-case rounds with failure probability at most $\delta$,
under weakly adaptive corruption and trusted setup.
Their protocol has communication complexity
$O\left(n^2\kappa\epsilon^{-1}\log\frac{1}{\delta}\right)$
when each authenticated vote has size $O(\kappa)$.
Taking $\delta=2^{-\kappa}$ gives $O(\kappa)$ rounds
and $O(n^2\kappa^2)$ communication for constant $\epsilon$.

For communication under static corruption, the flooding-based
construction of Blum et al.~\cite{blum2023communication}
achieves near-linear dependence on $n$, assuming a trusted
PKI for signatures and verifiable random functions.
Its communication complexity is
$O\bigl(n\kappa^3(\log n+\kappa)\bigr)$
bits for constant $\epsilon$, while its $O(\kappa)$ stages
of $O(\log n)$-round flooding give $O(\kappa\log n)$ rounds.
The sparse communication pattern relies on static corruption.
Thus, the strongest communication and latency guarantees
are obtained under different assumptions.

Setup requirements provide another distinction.
Tsimos, Loss, and Papamanthou~\cite{tsimos2022gossiping}
give a single-sender construction with $O(n^2\kappa^2)$
communication using a plain public-key setup against
static corruption.
Alexandru et al.~\cite{alexandru2025sublinear} achieve
sublinear-round dishonest-majority broadcast with a
bulletin-board PKI and an unstructured uniform reference
string, without a trusted dealer, using NIZKs and
time-lock puzzles.

\paragraph{\textbf{Extension protocols}}
Earlier work by Hirt and Raykov~\cite{hirt2014multivalued}
achieves optimal $O(nL)$ communication for sufficiently
long inputs when $t<n$.
Their computational extension takes $O(n^2)$ rounds
when short broadcasts are treated as ideal oracle calls.
Instantiating these calls with Dolev--Strong gives
$O(n^3)$ rounds and $O(nL+n^5\kappa)$ communication.
Ganesh and Patra~\cite{ganesh2016broadcast} reduce both
the extension's round complexity and the number of rounds
invoking short broadcasts to $O(n)$, yielding $O(n^2)$
actual rounds with a linear-round broadcast primitive.
Chongchitmate and Ostrovsky~\cite{chongchitmate2018information}
study the information-theoretic setting and achieve
$O(n^3)$ rounds while retaining optimal communication
for sufficiently long messages.
These results establish communication-efficient long-input
broadcast in their respective settings, but do not preserve
the latency of fast short-input protocols.
Moreover, their communication becomes $O(nL)$ only when
$L$ is sufficiently large to dominate the additive overhead.

Nayak et al.~\cite{nayak2020improved} give an extension
for $t<(1-\epsilon)n$, with constant $\epsilon>0$,
whose communication complexity is
\[
    O\bigl(\Comm(\Pi_\kappa)+nL+n^2\kappa+n^3\bigr).
\]
Their dishonest-majority construction first broadcasts a
short commitment and then performs $t+1$ iterations of
dissemination, forwarding, and reconstruction.
This adds $\Theta(t+1)$ rounds, or $\Theta(n)$ when
$t=\Theta(n)$, independently of the latency of the
short-input BB.

More recent constructions use erasure coding proof systems
\cite{alhaddad2025efficient,collins2025}.
In particular, Collins et al.~\cite{collins2025} propose
an extension for parallel broadcast with three additional
rounds and communication
$O(\Comm(\Pi_\kappa)+n^2L+n^3\kappa)$.
Their construction invokes this short protocol with a
local predicate requiring possession of the selected
preimage.
However, the generic transformation requires additional
justification: ordinary BB does not necessarily preserve
agreement when processes apply different local predicates,
nor does ordinary validity imply that a decided commitment
has a preimage at an honest process.
We discuss this gap below.

\subsection{The Local-Validation Gap}
\label{sec:local-validation-gap}

The extension of Collins et al.~\cite{collins2025} follows
a disperse--agree--retrieve approach: disseminate the long
input, agree on a short commitment, and reconstruct its
preimage.
During agreement, it uses the local predicate
\[
\begin{aligned}
Q_i(c)=1 \quad\Longleftrightarrow\quad
& p_i\text{ has received }M\text{ from }p_s\\
& \text{with }\mathsf{digest}(M)=c.
\end{aligned}
\]
Different honest processes may evaluate this predicate
differently, so adding it to an ordinary BB protocol
requires a separate correctness argument.

In particular, ``filtering'' Dolev--Strong messages using
$Q_i$ can violate agreement.
A faulty source sends a preimage and its signed commitment
only to one honest process $p_a$.
Process $p_a$ accepts the commitment and forwards its
signature chain.
Another honest process $p_b$ receives this chain on time
but discards it because it lacks the preimage.
If no further values are introduced, $p_a$ decides the
commitment while $p_b$ decides $\perp$.

Forwarding preimages during agreement can repair this
particular failure, provided that processes verify and
retain relayed preimages and the protocol allows
sufficient time for dissemination.
However, naive all-to-all forwarding costs $O(n^2L)$
per candidate.
An ECP system~\cite{alhaddad2021succinct} reduces the
cost per candidate, but a faulty source can introduce
many distinct commitments.
Recovering every candidate repeats this cost, whereas
independently limiting forwarding to one candidate can
leave honest processes with different preimages and
prevent the required dissemination.
Adding an equivocation notification does not
resolve this issue either.
For example, a local rule that outputs $\perp$ upon
receiving an equivocation proof can cause disagreement
if the proof reaches only some honest processes immediately
before the decision deadline, while others decide a
unique commitment.
Such evidence must be incorporated into the protocol's
forwarding and decision rules.

Thus, there remains a gap in the correctness argument
of the proposed generic transformation.

\section{Model}\label{sec:model}

\paragraph{\textbf{Processes and communication}}
We consider $n\geq 2$ processes $p_1,\ldots,p_n$ connected by
authenticated point-to-point channels.
We consider a \emph{weakly adaptive Byzantine adversary}
that may corrupt processes during the execution, subject to a
total corruption budget of $t<n$.
Once corrupted, a process may behave arbitrarily.
However, the adversary cannot revoke, erase, or modify messages
that a process has already sent, even if that process is
subsequently corrupted.
In particular, messages sent by an honest process to all
recipients in a sending step remain in transit and are
delivered to their intended honest recipients.

We denote by $\HH$ the set of processes that are never
corrupted during the execution, so that $|\HH|\geq n-t$.
An honest-to-honest message arrives within $\Delta$ time
units.
As usual in the synchronous round model, local computation
takes place at prescribed processing steps, and $\Delta$
does not impose a bandwidth bound.

The source $p_s$, input length $L$, and all public parameters
are common knowledge.
Communication counts the total number of bits transmitted
by processes while they are honest.

We denote by $\kappa$ the security parameter and assume
a collision-resistant hash family with $\kappa$-bit outputs.

\paragraph{\textbf{Byzantine broadcast}}
Module~\ref{mod:bb} specifies broadcast over an input
domain $\mathcal V$.
For $L$-bit broadcast, take $\mathcal V=\{0,1\}^L$.

\begin{figure}[htbp]
\begin{framedprotocol}
\protocoltitle{module}{Module}{Byzantine Broadcast}
\label{mod:bb}
\begin{algorithmic}[1]
\Statex \textbf{Parameters:}
\begin{itemize}
    \item A distinguished source $p_s$.
    \item An input domain $\mathcal V$ and a default symbol $\bot\notin\mathcal V$.
\end{itemize}

\medskip
\Statex \textbf{Events:}
\begin{itemize}
    \item \emph{request} $\submit(v\in\mathcal V)$, issued by $p_s$.
    \item \emph{indication} $\deliver(v\in\mathcal V\cup\{\bot\})$.
\end{itemize}
\medskip
\Statex \textbf{Properties:}
\begin{itemize}
    \item \emph{Agreement:} no two honest processes deliver different values.
    \item \emph{Validity:} if $p_s$ is honest and submits $v$, only $v$ can be delivered. 
    \item \emph{Termination:} every honest process eventually delivers.
\end{itemize}
\end{algorithmic}
\end{framedprotocol}
\end{figure}

\paragraph{\textbf{Lock-step formulation}}
We describe a Byzantine broadcast protocol in a generic
lock-step formulation, where time is divided into synchronous
rounds of duration $\Delta$.
Each process $p_i$ maintains a local state $s_i$ and a
vector of outgoing messages $\boldsymbol{M}_i^s$.
At the beginning of each round, $p_i$ sends
$\boldsymbol{M}_i^s[j]$ to each process $p_j$ whenever
the corresponding entry is nonempty, and records the first
message received from each process in a receive vector
$\boldsymbol{M}_i^r$.
For simplicity of simulation, we allow processes to send
an explicit $\perp$ message.
Such a message occupies the corresponding receive slot
but is interpreted by the transition function exactly
as if no message had been received.
At the end of each round, each process updates its local
state and determines the messages to be sent in the next
round using a transition function
\[
    \mathsf{update}:
    (s_i,\boldsymbol{M}_i^r, r_i)
    \mapsto
    (s_i',\boldsymbol{M}_i^{s'}),
\]
where $r_i$ denotes fresh local random bits.
For simplicity, we omit these random bits from the notation
in the remainder of the paper.
The initial state and outgoing messages are determined
by an initialization function, which may also use randomness,
with only the designated source receiving an input value.
The initialization and update functions may also produce
a delivery event.
A process completes the protocol only after performing
all mandatory sends.

\paragraph{\textbf{Positive and negative messages}}
Consider a BB protocol with input domain $\mathcal V$
and message space $\mathcal M$.
We associate each message with the set of values that
it supports, using a function
\[
    \mathsf{supp}:
    \mathcal M\cup\{\perp\}\rightarrow 2^{\mathcal V},
    \qquad
    \mathsf{supp}(\perp)=\emptyset.
\]
Intuitively, a message supports a value $v$ if it
carries protocol evidence associated with $v$,
such as the value itself, a commitment to the value,
or authenticated information derived from it.

A message $m$ is called \emph{positive} if
$\mathsf{supp}(m)\neq\emptyset$, and \emph{negative}
otherwise.
A positive message may support multiple values,
for example when it contains evidence of equivocation.
A negative message contains no evidence supporting
any particular value and may be generated independently
of the source's input.

The support function is part of the protocol specification:
it captures the semantic role of messages rather than
their concrete representation.
In particular, the support of a compound message includes
the values supported by its relevant components.
For an honest process $p_i$, let
\[
    \mathcal K_i
    :=
    \bigcup_{\substack{m\text{ previously observed}\\
                      \text{by }p_i}}
    \mathsf{supp}(m)
\]
denote the set of values supported by messages that
$p_i$ has previously observed.
For the designated source with input $v_s$, we additionally
include its own input, defining
\[
    \mathcal K_s
    :=
    \{v_s\}
    \cup
    \bigcup_{\substack{m\text{ previously observed}\\
                      \text{by }p_s}}
    \mathsf{supp}(m).
\]

\begin{definition}[Positive-compatible Byzantine broadcast]
\label{def:positive}
A BB protocol with input domain $\mathcal V$ is
\emph{positive-compatible} if there exists a publicly known,
efficiently computable support function
$\mathsf{supp}$ such that, in every execution, every
process $p_i$ that is honest at the relevant step satisfies:

\begin{enumerate}
    \item \emph{Positive-message causality:}
    Whenever $p_i$ sends a message $m$,
    \[
        \mathsf{supp}(m)\subseteq\mathcal K_i.
    \]
    In particular, an honest non-source process cannot
    send a message supporting a value that it has not
    previously observed, while an honest source may
    initially send messages supporting its own input.

    \item \emph{Positive-output justification:}
    Whenever $p_i$ outputs a value $v\in\mathcal V$,
    \[
        v\in\mathcal K_i.
    \]
    Thus, an honest process cannot output a non-default
    value without previously obtaining evidence
    supporting that value, except when it is the source
    outputting its own input.
\end{enumerate}
\end{definition}

The definition is intended for protocols whose default
output is a distinguished symbol outside $\mathcal V$.
If a protocol uses some $v_{\mathrm{def}}\in\mathcal V$
as its default, the output-justification requirement
is imposed only on
$\mathcal V\setminus\{v_{\mathrm{def}}\}$.

Positive compatibility formalizes the intuition that
honest processes cannot create value-dependent information
from nothing.
Every value supported by a message sent by an honest
process must either originate from the source's input or
have appeared in previously observed protocol evidence.
Likewise, an honest process cannot decide a non-default
value without corresponding evidence.

We expect this property to hold for many classical and
state-of-the-art Byzantine broadcast protocols.
We will later show that several state-of-the-art protocols
satisfy these conditions.

\paragraph{\textbf{Erasure coding proofs and commitments}}
We use an erasure coding proof (ECP) system~\cite{alhaddad2021succinct}.
Let $k=n-t$. An ECP system consists of three algorithms:
\begin{itemize}
    \item $\mathsf{Prove}(M)$ takes a message $M\in\{0,1\}^L$ and
    outputs
    \[
        \left(c,\{(x_j,\pi_j)\}_{j\in[n]}\right),
    \]
    where $c\in\{0,1\}^{\kappa}$ is a short commitment, $x_j$
    is the $j$-th erasure-coded fragment, and $\pi_j$ is its
    authentication proof.

    \item $\mathsf{Verify}(c,j,x_j,\pi_j)$ determines whether
    $(x_j,\pi_j)$ is a valid opening of position $j$ under $c$.

    \item $\mathsf{Decode}(\{(j,x_j)\}_{j\in J})$ reconstructs a
    message from $k$ fragments with distinct indices, or returns
    $\bot$.
\end{itemize}

We assume that $\mathsf{Prove}$ induces a deterministic, publicly
computable commitment to each message, denoted by
$\mathsf{digest}(M)$: every invocation of $\mathsf{Prove}(M)$
produces $c=\mathsf{digest}(M)$. In particular, any process
holding $M$ can compute its commitment and all authenticated
fragments.

We require the following properties, except with negligible
probability in the security parameter $\kappa$:
\begin{itemize}
\item \emph{Correctness:}
    If
    $\mathsf{Prove}(M) = \left(c,\{(x_j,\pi_j)\}_{j\in[n]}\right)$,
    then $\mathsf{Verify}(c,j,x_j,\pi_j)=1$ for every
    $j\in[n]$, and any $k$ fragments with distinct indices
    decode to $M$.

    \item \emph{Binding and fragment consistency:} It is
    computationally infeasible to find distinct messages $M\ne M'$
    with $\mathsf{digest}(M)=\mathsf{digest}(M')$, or two
    different fragments $x\ne x'$ with valid openings at the
    same index under one commitment. Moreover, if
    $c=\mathsf{digest}(M)$ and
    $\mathsf{Verify}(c,j,x,\pi)=1$, then $x$ is the $j$-th
    fragment output by $\mathsf{Prove}(M)$.
\end{itemize}

The size of a fragment and its proof is
\[
    |x_j|+|\pi_j|
    =O\!\left(\frac{L}{n-t}+\rho\right),
\]
where $L$ is the bit length of the message and $\rho$
denotes the per-fragment authentication overhead.
For example, succinct ECP constructions~\cite{alhaddad2021succinct} can achieve
$\rho=O(\kappa)$ under suitable setup assumptions, whereas
transparent constructions may have $\rho=O(\kappa\log n)$.

\paragraph{\textbf{Recovery}}
Module~\ref{mod:recovery} specifies a recovery primitive for one
common commitment $c$. An honest process may submit a candidate
message via $\mathsf{submit}(M)$ and may receive at most one
indication $\mathsf{deliver}(M)$.
\begin{figure}[htbp]
\begin{framedprotocol}
\protocoltitle{module}{Module}{$\mathsf{Recover}(c)$}
\label{mod:recovery}
\begin{algorithmic}[1]
\Statex \textbf{Parameters:}
\begin{itemize}
    \item A commitment $c\in\{0,1\}^{\kappa}$, and message length
    $L$.
\end{itemize}

\medskip
\Statex \textbf{Events:}
\begin{itemize}
    \item \emph{Request} $\mathsf{submit}(M)$, where
    $M\in\{0,1\}^L$ is a candidate message.
    \item \emph{Indication} $\mathsf{deliver}(M)$, where
    $M\in\{0,1\}^L$ is a recovered message.
\end{itemize}

\medskip
\Statex \textbf{Properties:}
\begin{itemize}
    \item \emph{Consistency:} If an honest process delivers
    $M$, then $\mathsf{digest}(M)=c$. In particular, no two
    honest processes deliver different messages, except with
    negligible probability.

    \item \emph{Validity:} If an honest process invokes
    $\mathsf{submit}(M)$ with $\mathsf{digest}(M)=c$ at time
    $\tau$, then every honest process delivers $M$ by time
    $\tau+2\Delta$.

    \item \emph{Synchronicity:} If an honest process delivers
    $M$ at time $\tau$, then every honest process delivers
    $M$ by time $\tau+2\Delta$.
\end{itemize}
\end{algorithmic}
\end{framedprotocol}
\end{figure}

\paragraph{\textbf{Complexity}}
Let $\mathsf{Execs}_\Pi$ denote the set of admissible executions
of protocol $\Pi$.
For an execution $e$, let $\mathsf{Lat}_\Pi(e)$ be the
smallest round by which all honest processes have completed
the invocation, including all mandatory sends.
Let $\mathsf{Comm}_\Pi(e)$ denote the total number of bits
sent by processes while uncorrupted during $e$.

A \emph{world} for $\Pi$ is a pair
$\mathcal W=(\mathcal A,c_I)$, where $\mathcal A$ is
an admissible adversary and $c_I$ is an input configuration,
i.e., a partial mapping from honest processes to their inputs.
Each world induces a probability distribution
$\Pr_{\mathcal W}$ over $\mathsf{Execs}_\Pi$ through
the random choices of the setup, protocol, and adversary.
We write $\mathbb E_{\mathcal W}$ for expectation under
this distribution.
We distinguish the following three complexity measures.

\emph{Deterministic protocols.}
We use worst-case latency and communication:
\[
\begin{aligned}
    \Lat_{\mathrm{det}}(\Pi)
        &:= \sup_{e\in\mathsf{Execs}_\Pi}
            \mathsf{Lat}_\Pi(e),\\
    \Comm_{\mathrm{det}}(\Pi)
        &:= \sup_{e\in\mathsf{Execs}_\Pi}
            \mathsf{Comm}_\Pi(e).
\end{aligned}
\]

\emph{Monte Carlo protocols.}
We use high-probability latency and communication bounds.
Fix a tail bound $\delta=\delta(\kappa)\in(0,1)$ in advance.
Define
\[
\begin{aligned}
    \Lat_{\mathrm{MC}}^\delta(\Pi)
        &:= \inf\bigl\{
            \ell\ge 0 :
            \forall \mathcal W,\;
            \Pr_{\mathcal W}
            [\mathsf{Lat}_\Pi>\ell]\le\delta
            \bigr\},\\
    \Comm_{\mathrm{MC}}^\delta(\Pi)
        &:= \inf\bigl\{
            c\ge 0 :
            \forall \mathcal W,\;
            \Pr_{\mathcal W}
            [\mathsf{Comm}_\Pi>c]\le\delta
            \bigr\},
\end{aligned}
\]
where $\mathcal W$ ranges over all admissible worlds.
Thus, each resource bound holds with probability at least
$1-\delta$, uniformly over adversaries and input configurations.
Throughout, \emph{with high probability} means that
$\delta(\kappa)$ is negligible in the security parameter
$\kappa$.

\emph{Las Vegas protocols.}
We use worst-case expected latency and communication:
\[
\begin{aligned}
    \Lat_{\mathrm{exp}}(\Pi)
        &:= \sup_{\mathcal W}
            \mathbb E_{\mathcal W}[\mathsf{Lat}_\Pi],\\
    \Comm_{\mathrm{exp}}(\Pi)
        &:= \sup_{\mathcal W}
            \mathbb E_{\mathcal W}[\mathsf{Comm}_\Pi].
\end{aligned}
\]
The expectations average over the random choices of the
setup, protocol, and adversary, while the suprema retain
the worst case over all admissible worlds.

When the protocol class is clear from context, we abuse
notation and write $\Lat(\Pi)$ and $\Comm(\Pi)$ for the
corresponding measures: worst-case complexity for
deterministic protocols, high-probability complexity for
Monte Carlo protocols, and worst-case expected complexity
for Las Vegas protocols.
\section{Technical Overview}
\label{sec:overview}

Our compiler separates agreement on a short digest from
dissemination of the corresponding long message.
It uses two short-input BB invocations: the first selects
a digest, while the second decides whether to deliver its
preimage~or~$\perp$.

\paragraph{\textbf{Agreeing on one digest}}
The source uses the ECP system to compute a digest
$c_s=\mathsf{digest}(M_s)$ of its input and broadcasts
$c_s$ using $\Pi_\kappa$.
If its common output is $\perp$, the long-input output
is also $\perp$.
Otherwise, all honest processes obtain the same digest $c$
and subsequently recover only its preimage.

Agreement on $c$ does not imply availability of its preimage:
a faulty source may withhold the message or reveal it only
to selected processes.
Thus, outputting the message when locally available and
$\perp$ otherwise can violate agreement.
Waiting indefinitely for the message avoids this immediate
disagreement but may violate termination.

\paragraph{\textbf{Recovering the selected message}}
Once $c$ is fixed, processes start $\Recover(c)$.
A process possessing a complete message $M$ with
$\mathsf{digest}(M)=c$ uses the ECP system to generate
$n$ authenticated fragments, any $n-t$ of which reconstruct
$M$.
It sends each process $p_j$ its designated fragment and proof.

Upon receiving its first valid fragment, an honest index
owner forwards it to everyone, without waiting to reconstruct
the complete message.
Since at least $n-t$ index owners are honest, dissemination
by one honest holder allows every honest process to
reconstruct within $2\Delta$.
A reconstructed candidate is delivered only after checking
its digest and initiating its own fragment distribution.
The recovery procedure therefore ensures that delivery
at one honest process leads to delivery everywhere within
two message delays.

Recovery alone does not resolve the unavailable-message
case: when no matching preimage becomes available, it need
not deliver anything.

\paragraph{\textbf{Agreeing on whether to deliver}}
Processes therefore run a fresh binary BB with the same
source, concurrently with recovery.
An honest source first submits its message to recovery and
then supplies input $1$ to this binary invocation.
A common binary output $1$ means delivering the preimage
of $c$; any other output means delivering $\perp$.

The difficulty is to ensure that a process cannot decide
$1$ without possessing the preimage, while preserving
the correctness of the underlying binary protocol.
Naively filtering messages before obtaining the preimage
is unsafe: one honest process may already possess the
preimage and send protocol evidence, while another honest
process filters this evidence and consequently does not
follow the underlying protocol, potentially causing
disagreement.
We overcome this difficulty by introducing a more refined
filtering rule that preserves all messages sent by honest
processes.

\paragraph{\textbf{Using positive compatibility}}
We call a message \emph{positive for $1$} when
$1\in\mathsf{supp}(m)$.
Positive compatibility gives two properties:
an honest non-source can send a message positive for $1$
only after observing such a message, and it can output $1$
only with corresponding evidence.
The source with input $1$ is the permitted exception.

Our wrapper passes a message positive for $1$ to the
binary protocol only after recovery has delivered the
preimage locally.
More precisely, if a process receives a message
positive for $1$ but has not yet recovered the preimage,
the wrapper replaces this message with $\perp$ in the
simulated execution of the underlying protocol.
We refer to this operation as \emph{filtering} a message.
All negative messages remain enabled.
Positive-message causality then ensures that an honest
process cannot send positive-for-$1$ evidence before
obtaining the preimage.
Likewise, positive-output justification ensures that an
honest process cannot decide $1$ before obtaining it.

\paragraph{\textbf{Preserving the underlying execution}}
Filtering messages modifies the underlying binary protocol,
so we must show that its correctness guarantees are preserved.
We establish this through simulation.
Each round of the binary protocol is simulated over
$2\Delta$ time, and filtering is applied only at the end
of the round, after processing recovery.

Consider a message positive for $1$ sent by an honest
process at the beginning of a simulated round.
By positive compatibility and the filtering rule,
its sender already possesses the preimage and has
initiated its distribution.
By the validity and synchronicity properties of
$\Recover$, all honest recipients recover the preimage
before applying the filter and therefore accept the message,
even if the sender is subsequently corrupted.

Consequently, no message sent by an honest process is
filtered.
Only messages sent by Byzantine processes may be removed,
which can be simulated by an adversary against the original
binary protocol, namely, by choosing not to send those
messages.
Thus, the filtered execution corresponds to a legal
execution of the underlying protocol, preserving its
agreement and termination guarantees.

Moreover, positive-output justification ensures that
if an honest process decides $1$, it already possesses
a preimage matching the agreed commitment.
By the binding property, all such preimages are identical.
If the binary protocol decides $0$, all honest processes
deliver $\perp$, even if some have recovered the preimage.

\paragraph{\textbf{Handling non-simultaneous termination}}
Another difficulty is that the underlying protocols may not
terminate simultaneously, as is the case for
Wan et al.~\cite{wan2020expected}.
Suppose that the completion times of honest processes
differ by at most a known constant $w$ logical rounds.
For the protocol of Wan et al.~\cite{wan2020expected},
we have $w=1$.
Processes may therefore start the second invocation at
different times, making it insufficient to simply double
the duration of each simulated round.

We handle this skew by increasing the duration of each
simulated round to $O((w + 1)\Delta)$ and separating its
send, filtering, and update steps into suitable windows.
In particular, filtering takes place at least two message
delays after the latest possible honest send, and all
received messages are finalized before any process
updates its state and generates new randomness.
This prevents an adaptive adversary from exploiting
randomness revealed by corrupting a process after its
update to influence messages or filtering decisions
in the same logical round.
Additionally, messages are tagged with their logical-round
identifiers and buffered if they arrive before the
corresponding round begins locally.

Processes also continue participating in recovery for a
bounded period after completing the binary protocol,
ensuring that early finishers can still assist processes
that are executing it.
For constant $w$, these adjustments increase latency
by only a constant factor and introduce no additional
communication.

\section{The Extension Protocol}
\label{sec:construction}

\subsection{Recovery}
\label{sec:recovery}

We first describe the recovery module used by our extension
protocol. Given a fixed commitment $c$, the module distributes
authenticated ECP fragments and allows honest processes to
reconstruct its preimage. We present the algorithm and establish
its correctness before introducing the compiler.

\begin{figure}[htbp]
\begin{framedprotocol}
\protocoltitle{algorithm}{Algorithm}{$\Recover(c)$ at process $p_i$}
\label{alg:recovery}
\begin{algorithmic}[1]
\Statex \textbf{Parameters:} Commitment $c$; ECP system with $k=n-t$
\Statex \textbf{Local variables:}
$F_i\gets\perp^n$,
$\mathit{distributed}_i\gets\mathsf{false}$,
$\mathit{forwarded}_i\gets\mathsf{false}$,
$\mathit{attempted}_i\gets\mathsf{false}$

\Upon{$\mathsf{submit}(M)$}
    \State $(c',\{(x_j,\pi_j)\}_{j\in[n]})
        \gets\mathsf{Prove}(M)$
    \If{$c'=c$ and not $\mathit{distributed}_i$}
        \State $\mathit{distributed}_i\gets\mathsf{true}$
        \For{each process $p_j$}
            \State Send $(j,x_j,\pi_j)$ to $p_j$
        \EndFor
        \State $\mathsf{deliver}(M)$
    \EndIf
\EndUpon

\Upon{receiving $(j,x_j,\pi_j)$ from $p_\ell$}
    \If{$\mathsf{Verify}(c,j,x_j,\pi_j)=1$}
        \If{$j=i$ and not $\mathit{forwarded}_i$}
            \State $\mathit{forwarded}_i\gets\mathsf{true}$
            \For{each process $p_q$}
                \State Send $(i,x_j,\pi_j)$ to $p_q$
            \EndFor
        \EndIf
        \If{$j=\ell$ and $F_i[j]=\perp$}
            \State $F_i[j]\gets x_j$
        \EndIf
    \EndIf

    \If{$|\{j:F_i[j]\neq\perp\}|\geq k$
        and not $\mathit{attempted}_i$}
        \State $\mathit{attempted}_i\gets\mathsf{true}$
        \State $M\gets\mathsf{Decode}(F_i)$
        \If{$M\neq\perp$ and $\mathsf{digest}(M)=c$}
            \State $\mathsf{submit}(M)$
        \EndIf
    \EndIf
\EndUpon
\end{algorithmic}
\end{framedprotocol}
\end{figure}

\begin{lemma}[Recovery]
\label{lem:recovery-correctness}
Algorithm~\ref{alg:recovery} implements
Module~\ref{mod:recovery}.
\end{lemma}

\begin{proof}
Consistency follows directly from the commitment check
before delivery and the binding property of the ECP.

For validity, suppose an honest process submits a matching
message $M$ at time $\tau$.
It sends each process $p_j$ its authenticated fragment
$(x_j,\pi_j)$.
By time $\tau+\Delta$, every honest process $p_j$ has
received its fragment and forwarded it to all processes.
If $p_j$ has already forwarded a fragment, ECP consistency
guarantees that the earlier fragment is identical.
Consequently, by $\tau+2\Delta$, every honest process
has received at least $n-t$ valid fragments with distinct
indices and can reconstruct $M$.
This proves validity.

Finally, a process delivers only after submitting $M$
and sending all its fragments.
The same argument therefore establishes synchronicity.
\end{proof}

\subsection{Long-Input Compiler}

We now present our compiler.
We first agree on a commitment and then run a
positive-compatible binary broadcast alongside recovery
to decide whether to deliver its preimage or $\perp$.
For simplicity, we initially assume that the underlying
BB protocols start and complete simultaneously at all
honest processes.
We handle non-simultaneous completion in the following
subsection.

Each invocation completes only after all mandatory sends.
The second invocation starts at the common completion
boundary of the first, and recovery remains active
through the common completion boundary of the second.
At every simulated round boundary, recovery is processed
before filtering, and all filtered receive vectors are
fixed before any seed update.

\begin{theorem}[Long-input BB extension]
\label{thm:bb-extension}
Let $t<(1-\epsilon)n$, for some constant $\epsilon>0$.
Suppose there exist a $\kappa$-bit BB protocol $\Pi_\kappa$
and a positive-compatible binary BB protocol $\Pi_1$,
with positive-output justification for $1$.
Let $D$ denote the recovery communication overhead, where
\[
    D=O\left(\frac{nL}{\epsilon}+n^2\kappa\right).
\]
Then there exists an $L$-bit BB protocol $\Pi_L$ satisfying\footnotemark
\[
\begin{aligned}
    \Lat(\Pi_L)
        &\leq \Lat(\Pi_\kappa)+2\Lat(\Pi_1)+O(1),\\
    \Comm(\Pi_L)
        &\leq \Comm(\Pi_\kappa)+\Comm(\Pi_1)+D.
\end{aligned}
\]
The compiler preserves the adversarial security of
the underlying protocols in the considered model.
\end{theorem}
\footnotetext{The complexity bounds are interpreted according to
the deterministic, Monte Carlo, or Las Vegas setting,
as defined in Section~\ref{sec:model}.}

\begin{figure}[htbp]
\begin{framedprotocol}
\protocoltitle{algorithm}{Algorithm}{Long-Input Extension Compiler $\mathsf{ExtendBB}$}
\label{alg:compiler}
\begin{algorithmic}[1]
\Statex \textbf{Local variable:} $M_i\gets\perp$

\Upon{$\mathsf{BB.submit}(M)$}
    \If{$p_i=p_s$}
        \State $(c_s,\{(x_j,\pi_j)\}_{j\in[n]})
            \gets\mathsf{Prove}(M)$
        \State $\Pi_\kappa.\mathsf{submit}(c_s)$
    \Else
        \State $\Pi_\kappa.\mathsf{submit}()$
    \EndIf
\EndUpon

\Upon{$\Pi_\kappa.\mathsf{deliver}(c)$}
    \If{$c=\perp$}
        \State $\mathsf{BB.deliver}(\perp)$
        \State \Return
    \EndIf
    \State Initialize $\Recover(c)$
    \If{$p_i=p_s$}
        \State $\Recover.\mathsf{submit}(M)$
        \State $\mathsf{EnhBB}(\Pi_1).\mathsf{submit}(1)$
    \Else
        \State $\mathsf{EnhBB}(\Pi_1).\mathsf{submit}()$
    \EndIf
\EndUpon

\Upon{$\Recover.\mathsf{deliver}(M)$}
    \State $M_i\gets M$
\EndUpon

\Upon{$\mathsf{EnhBB}(\Pi_1).\mathsf{deliver}(v)$}
    \If{$v=1$}
        \State $\mathsf{BB.deliver}(M_i)$
    \Else
        \State $\mathsf{BB.deliver}(\perp)$
    \EndIf
\EndUpon

\end{algorithmic}
\end{framedprotocol}
\end{figure}

\begin{figure}[htbp]
\begin{framedprotocol}
\protocoltitle{algorithm}{Algorithm}{Enhanced Byzantine Broadcast $\mathsf{EnhBB}(\Pi)$}
\label{alg:enhanced-bb}
\begin{algorithmic}[1]
\Statex \textbf{Parameters:}
support function $\mathsf{supp}$;
stored message $M_i$ (initially $\perp$)

\Statex \textbf{Local state:}
state $s_i$ and outgoing messages $\boldsymbol{M}_i^s$
of $\Pi$;
received messages $\boldsymbol{M}_i^r$

\State Initialize $\Pi$ using its original initialization function
\State $\boldsymbol{M}_i^r\gets\perp^n$
\State Send the initial messages prescribed by $\Pi$

\Upon{receiving message $m$ from $p_j$ for the first time during round $r$}
    \State $\boldsymbol{M}_i^r[j]\gets m$
\EndUpon
\For{each logical round $r$ of $\Pi$}
    \State Wait until $2\Delta$ after the beginning of round $r$
    \State $\widehat{\boldsymbol{M}}_i^r\gets\boldsymbol{M}_i^r$
    \For{each process $p_j$} \label{line:filter_step_begin}
        \If{$1\in\mathsf{supp}(\boldsymbol{M}_i^r[j])$ and $M_i=\perp$}
            \State $\widehat{\boldsymbol{M}}_i^r[j]\gets\perp$
        \EndIf
    \EndFor \label{line:filter_step_end}
    \State $(s_i,\boldsymbol{M}_i^s)
        \gets\mathsf{update}(s_i,\widehat{\boldsymbol{M}}_i^r)$
    \State $\boldsymbol{M}_i^r\gets\perp^n$
    \For{each process $p_j$}
        \If{$\boldsymbol{M}_i^s[j]\neq\perp$}
            \State Send $\boldsymbol{M}_i^s[j]$ to $p_j$
        \EndIf
    \EndFor

\EndFor
\end{algorithmic}
\end{framedprotocol}
\end{figure}

\begin{lemma}[Enhanced binary broadcast]
\label{lem:enhanced-bb-correctness}
Suppose $\Pi_1$ is positive-compatible.
Fix a common commitment $c$ and run
Algorithm~\ref{alg:enhanced-bb} alongside
the recovery protocol of Module~\ref{mod:recovery}
at every process.
Assume that each $M_i$ is initially $\perp$ and is
set to $M$ upon $\Recover(c).\mathsf{deliver}(M)$.
Assume that the honest source submits a preimage $M$
satisfying $\mathsf{digest}(M)=c$ to $\Recover(c)$
and then provides input $1$ to $\Pi_1$.
Then Algorithm~\ref{alg:enhanced-bb}
simulates a legal execution of $\Pi_1$ and
inherits its BB guarantees.
The simulation preserves the joint distribution of
logical-round completion time and honest core communication.
Moreover, if an honest process $p_i$ delivers $1$,
then it holds $M_i$ satisfying
$\mathsf{digest}(M_i)=c$.
\end{lemma}

\begin{proof}[Proof of Lemma~\ref{lem:enhanced-bb-correctness}]
Write $\widehat{\Pi}_1$ for
Algorithm~\ref{alg:enhanced-bb}.
Fix an admissible world
$\mathcal W=(\mathcal A,c_I)$
for $\widehat{\Pi}_1$ satisfying the lemma's premises.
We construct an admissible online adversary
$\mathcal A^\star$ against $\Pi_1$ and let
$\mathcal W^\star$ denote the corresponding seed world,
with the same binary input configuration.
We couple the executions using identical seed setup
and identical honest seed random tapes, sampling all
remaining randomness according to its prescribed
distribution.
We show that corresponding seed states, outgoing packets,
delivery events, and completion events coincide while
the processes remain uncorrupted.

We say that a message is \emph{accepted} by the enhanced
seed at $p_i$ if it is recorded in $\boldsymbol{M}_i^r$
and survives the filtering step
(lines~\ref{line:filter_step_begin}--\ref{line:filter_step_end}).
Only these accepted messages are presented to the seed
transition function.

We proceed by induction on logical rounds.
Initialization uses the same seed inputs, setup, and
random tapes, and therefore produces the same seed
states, outgoing packets, and seed events.
The prescribed initialization order processes the
source's local recovery delivery before supplying
input $1$ to the seed.

Suppose the executions agree through the beginning
of logical round $r$, whose physical starting time
in the enhanced execution is $T$.
Consider a packet $m$ supporting $1$ that is sent
by $p_j$ while uncorrupted.
By the induction hypothesis and positive-message
causality of $\Pi_1$, either $p_j$ is the source
with input $1$, or $p_j$ previously accepted a
packet supporting $1$.
In the first case, the prescribed initialization order
ensures that the source has already submitted a matching
preimage to $\Recover(c)$.
In the second case, the earlier packet could have passed
the filter only after $p_j$ received a matching preimage
from $\Recover(c)$.
Thus, the validity property of $\Recover(c)$ applies
in the first case, and the synchronicity property
in the second.
Since the corresponding submission or delivery occurred
no later than time $T$, both properties guarantee that
every process remaining honest through time $T+2\Delta$
obtains a matching preimage of $c$ by that time.
Since recovery events are processed before filtering,
$m$ is not removed by the filter at any such recipient.
Packets not supporting $1$ are never removed.
Consequently, every packet removed by the filter
at an uncorrupted recipient was sent after its sender
became corrupted.

We now describe the corresponding round of
$\mathcal A^\star$.
It internally simulates $\mathcal A$ and the enhanced
execution's recovery and buffering operations,
reproducing the corruption choices at corresponding
logical steps.
Whenever the simulated adversary $\mathcal A$ corrupts
a process $p_i$, $\mathcal A^\star$ corrupts the same
process in the seed execution and obtains its current
seed state.
It provides $\mathcal A$ with this state together with
the recovery state and buffered messages maintained
for $p_i$ in the simulation.
Thus, $\mathcal A$ receives the same information as
upon corrupting $p_i$ in the enhanced execution.
In each logical round, $\mathcal A^\star$ schedules
incoming seed packets at the end of the round,
immediately before the seed update.
Their contents and order are determined by the
enhanced execution's buffering and filtering,
as described next.
Once the enhanced execution's filtering decisions
are fixed, $\mathcal A^\star$ reproduces the
per-sender packet order at every still-uncorrupted
recipient, with the following modification:
if the first packet from a sender is removed by
the filter, $\mathcal A^\star$ replaces that packet
with an explicit $\perp$ packet.
As shown above, every such replacement concerns
a post-corruption transmission and is therefore
a permitted Byzantine action.
All pre-corruption transmissions are delivered unchanged.
An explicit $\perp$ occupies the first-message slot
and is interpreted by the seed transition function
as an empty entry.
Subsequent packets from the same sender are therefore
ignored exactly as in the enhanced execution.
If the first packet survives filtering, it is
delivered unchanged; if no packet is received,
the corresponding entry remains empty.
Hence, every still-uncorrupted process receives
exactly the same vector as input to its seed
transition function in both executions.

The construction is online: recovery, buffering, and
filtering depend only on the current execution history,
and all filtering decisions are fixed before the next
seed update.
Thus, $\mathcal A^\star$ determines the current round's
deliveries without accessing unrevealed honest randomness
or information from future seed steps.
It is admissible, as it respects the corruption budget,
the delivery requirements, and the prohibition on
modifying pre-corruption transmissions.
Since the received vectors and coupled random choices
are identical, the seed updates produce identical
states, outgoing packets, and delivery and completion
events.
This completes the induction.

Let $\widehat T$ and $\widehat C$ denote the enhanced
execution's logical-round core completion time and
honest core communication, respectively.
Under the coupling, completion events coincide,
and the wrapper sends exactly the same nonempty
core packets, with the same encodings and corresponding
corruption events.
Therefore, the completion time and the number of
core bits sent while uncorrupted are equal in
the two executions.
Consequently, for every $\ell,b\in[0,+\infty]$,
\[
    \Pr_{\mathcal W}
        [\widehat T\le\ell,\ \widehat C\le b]
     =
    \Pr_{\mathcal W^\star}
        [\mathsf{Lat}_{\Pi_1}\le\ell,\
         \mathsf{Comm}_{\Pi_1}\le b].
\]
This is precisely equality of the joint distributions
of logical-round completion time and honest core
communication.
Since honest delivery events also coincide,
the agreement, validity, and termination guarantees
of $\Pi_1$ carry over with the same probability
guarantees.

Finally, positive-output justification ensures that
an honest process deciding $1$ is either the source
with input $1$, or has previously accepted a message
positive for $1$.
In both cases, it already possesses a matching preimage
of $c$, as required.
\end{proof}

\begin{proof}[Proof of Theorem~\ref{thm:bb-extension}]
We are now ready to show that Algorithm~\ref{alg:compiler}
implements Module~\ref{mod:bb} with the claimed
latency and communication bounds.
We first establish correctness whenever the required
seed and recovery guarantees hold.

If the first invocation delivers $\perp$, all honest
processes deliver $\perp$.
Otherwise, agreement of $\Pi_\kappa$ ensures that all
honest processes initialize recovery with the same
commitment $c$ at its common completion boundary.
If the source is uncorrupted at this boundary, validity
gives $c=\mathsf{digest}(M_s)$.
The source submits $M_s$ to recovery and processes
its local recovery delivery before initializing the
enhanced binary invocation with input $1$.

By Lemma~\ref{lem:enhanced-bb-correctness}, the second
invocation inherits the binary BB guarantees.
If its common output is not $1$, all honest processes
deliver $\perp$.
If its common output is $1$, every honest process
already possesses a preimage of $c$.
Recovery consistency makes these preimages identical.
This proves agreement.

If the source remains honest, validity of $\Pi_\kappa$
gives $c=\mathsf{digest}(M_s)$, and validity of the
second invocation forces output $1$.
Recovery consistency then implies that every honest
process delivers $M_s$, establishing validity.

Termination follows from termination of the two
invocations.
A binary output of $1$ requires no additional recovery
wait because its preimage is already available.
Early delivery does not stop mandatory core actions
or recovery before the common completion boundary.

\emph{Complexity.}
By Lemma~\ref{lem:enhanced-bb-correctness}, whenever its
premises hold, the enhanced binary invocation preserves
the joint distribution of logical-round completion time
and honest core communication of a corresponding legal
execution of $\Pi_1$.
We establish the complexity bounds separately for the
deterministic, Monte Carlo, and Las Vegas settings.

Fix an admissible world $\mathcal W$ for $\Pi_L$.
Let $T_\kappa$ and $C_\kappa$ denote the completion time
and communication of the first invocation.
Let $T_1$ and $C_1$ denote the logical-round completion
time and core communication of the enhanced binary
invocation, setting both to zero when it is skipped.
Write $T_L$ and $C_L$ for the completion time and
communication of the entire execution.

The first invocation uses its original round duration,
whereas each logical round of the second takes $2\Delta$.
The second invocation starts at the first invocation's
common completion boundary, and recovery runs concurrently.
Thus, whenever the first invocation satisfies its BB
guarantees, the coupling gives
\[
\begin{aligned}
    T_L &\leq T_\kappa+2T_1+O(1),\\
    C_L &\leq C_\kappa+C_1+D.
\end{aligned}
\]
Here, $D$ bounds recovery communication.
Each process, while uncorrupted, distributes fragments
at most once and forwards its own fragment at most once.
Recovery therefore sends $O(n^2)$ such messages,
each of size $O(L/(n-t)+\kappa)$.
Since $n-t>\epsilon n$,
\[
    D
    =O\left(\frac{n^2L}{n-t}+n^2\kappa\right)
    =O\left(\frac{nL}{\epsilon}+n^2\kappa\right).
\]

\emph{Deterministic protocols.}
The execution-wise inequalities hold in every admissible
execution, and each invocation's costs are bounded by
the corresponding worst-case seed complexities.
Taking suprema over executions gives
\[
\begin{aligned}
    \Lat_{\mathrm{det}}(\Pi_L)
        &\leq \Lat_{\mathrm{det}}(\Pi_\kappa)
             +2\Lat_{\mathrm{det}}(\Pi_1)+O(1),\\
    \Comm_{\mathrm{det}}(\Pi_L)
        &\leq \Comm_{\mathrm{det}}(\Pi_\kappa)
             +\Comm_{\mathrm{det}}(\Pi_1)+D.
\end{aligned}
\]

\emph{Monte Carlo protocols.}
Let $\delta_\kappa$ and $\delta_1$ be the prescribed
resource-tail bounds for the two seeds.
Let $\eta_\kappa$ bound the probability that the first
invocation fails its BB guarantees, uniformly over
admissible worlds, and set
$\delta=\eta_\kappa+\delta_\kappa+\delta_1$.
Whenever the first invocation succeeds, the simulation
lemma applies to the second invocation and transfers
its seed resource bounds.
For either latency or communication, the total bound
can therefore be exceeded only if the first invocation
fails its BB guarantees or one of the two seed
resource bounds is exceeded.
By the uniform seed guarantees and a union bound,
\[
\begin{aligned}
    \Lat_{\mathrm{MC}}^\delta(\Pi_L)
        &\leq \Lat_{\mathrm{MC}}^{\delta_\kappa}(\Pi_\kappa)
             +2\Lat_{\mathrm{MC}}^{\delta_1}(\Pi_1)+O(1),\\
    \Comm_{\mathrm{MC}}^\delta(\Pi_L)
        &\leq \Comm_{\mathrm{MC}}^{\delta_\kappa}(\Pi_\kappa)
             +\Comm_{\mathrm{MC}}^{\delta_1}(\Pi_1)+D.
\end{aligned}
\]
Each bound holds with probability at least $1-\delta$,
uniformly over admissible worlds.
If $\eta_\kappa$, $\delta_\kappa$, and $\delta_1$
are negligible, then so is $\delta$.

\emph{Las Vegas protocols.}
By the simulation lemma
the expected costs of each invocation are bounded by
the corresponding worst-case expected seed complexities.
Taking expectations, applying linearity of expectation,
and then taking the supremum over admissible worlds gives
\[
\begin{aligned}
    \Lat_{\mathrm{exp}}(\Pi_L)
        &\leq \Lat_{\mathrm{exp}}(\Pi_\kappa)
             +2\Lat_{\mathrm{exp}}(\Pi_1)+O(1),\\
    \Comm_{\mathrm{exp}}(\Pi_L)
        &\leq \Comm_{\mathrm{exp}}(\Pi_\kappa)
             +\Comm_{\mathrm{exp}}(\Pi_1)+D.
\end{aligned}
\]

\end{proof}

\subsection{Nearly Simultaneous Termination}
\label{sec:termination-skew}

The underlying protocols may complete at different times,
causing processes to start the second invocation with some
skew.
We handle this by lengthening the simulated rounds to
accommodate the different starting times and leave enough
time for recovery before filtering.
Processes also continue recovery for a bounded period
after local completion, so that early finishers can still
help others.
For simplicity, we first consider a static adversary,
which chooses the corrupted processes before execution.
We discuss adaptive corruption at the end of this subsection.

Assume a known constant $w\geq1$ such that, in each
underlying invocation, honest completion times differ
by at most $w$ logical rounds.
Completion includes all mandatory sends.
The case $w=0$ is covered by the preceding subsection.

\paragraph{\textbf{Starting the second invocation}}
Let $a_i$ be the time at which honest process $p_i$
completes the first invocation, and define
\[
    a_{\min}=\min_{i\in\HH}a_i,
    \qquad
    a_{\max}=\max_{i\in\HH}a_i.
\]
Since the first invocation starts synchronously,
\[
    a_{\max}-a_{\min}\leq w\Delta.
\]

Each process stores the first invocation's output upon
delivery, but starts the second invocation only upon
local completion.
If the output is $\perp$, it delivers $\perp$.
Otherwise, at time $a_i$, it initializes recovery for
the agreed commitment $c$ and initializes the binary seed.
An honest source submits its matching preimage to recovery
and processes its recovery delivery before initializing
the seed with input $1$.

Recovery packets arriving before initialization are
buffered and verified once the commitment is known.
Invalid packets do not prevent later valid fragments
from being processed.
Core packets carry session and logical-round identifiers.
For each sender and logical round, the receiver keeps
the first packet, including packets arriving before that
round starts locally.
Once the round's input is frozen, later packets cannot
change it.
Packets for future rounds are kept separately.

\paragraph{\textbf{Simulating a round}}
Each process waits $w\Delta$ once after initialization,
then sends its initial core messages.
Thereafter, each logical round proceeds as follows:
\begin{enumerate}
    \item After sending, wait $(w+1)\Delta$, then freeze
    and filter the messages for this logical round.

    \item Wait another $w\Delta$, then update the seed
    using only the frozen messages.
    Forward any delivery event and send the messages
    prescribed for the next logical round.
\end{enumerate}
A process completes its execution of the underlying
binary broadcast protocol only after performing all
mandatory sends.
If completion occurs during initialization, it is
reported at the first scheduled send step, after
performing these sends.

Thus, consecutive sending steps are separated by
\[
    B=(2w+1)\Delta.
\]
More precisely, for $r\geq0$, let $S_i(r)$,
$F_i(r)$, and $U_i(r)$ denote the times at which
$p_i$ sends its messages, filters the received messages,
and updates its local state, respectively:
\[
\begin{aligned}
    S_i(r)&=a_i+w\Delta+rB,\\
    F_i(r)&=S_i(r)+(w+1)\Delta,\\
    U_i(r)&=S_i(r)+B=S_i(r+1).
\end{aligned}
\]

Recovery runs throughout.
At coincident timestamps, recovery is processed first,
followed by filtering, seed updates, and sends.

The initial wait ensures that all honest recovery services
have started before the first honest core send.
The wait before updating ensures that all honest processes
have frozen their current-round inputs before any update
reveals new information.
Under static corruption, an early process may then send
its next-round messages while another process has not yet
updated: the latter's input is already fixed, and next-round
packets cannot change it.

Although recovery may take $2\Delta$, it need not start
at the positive packet's sending time.
An honest positive sender already has the preimage by
its preceding filtering step, at least $w\Delta$ before
sending.
The proof below uses this earlier distribution to justify
the shorter round duration.

\paragraph{\textbf{Recovery after local completion}}
After completing its binary core, each process continues
recovery for an additional $G=wB+(w+1)\Delta$ time units.
It performs any remaining recovery actions during this
period, but sends no additional core messages.

\paragraph{\textbf{Bounded termination skew}}
We now extend Theorem~\ref{thm:bb-extension} to protocols
with non-simultaneous termination.

\begin{theorem}[Extension with bounded termination skew]
\label{thm:bb-extension-skew}
Under the assumptions of Theorem~\ref{thm:bb-extension},
but allowing a termination window of at most $w$ rounds
and restricting to static adversaries, the modified
construction preserves the same communication bound
and achieves delivery latency at most
$
    \Lat(\Pi_\kappa)
    +(2w+1)\Lat(\Pi_1)+O(w).
$
In particular, for constant $w$, the latency overhead
remains a constant factor.
\end{theorem}

\begin{proof}
First consider the same construction with honest recovery
services remaining active indefinitely.
All maxima and minima below range over honest processes.

\emph{Recovery.}
Suppose an honest holder initiates distribution of a
matching preimage at time $\tau$.
Buffered packets are processed once recovery is initialized.
Every honest index owner therefore processes its fragment
by $\max\{\tau,a_{\max}\}+\Delta$ and forwards it.
At least $n-t$ such fragments reach every honest process
by $\max\{\tau,a_{\max}\}+2\Delta$.
Earlier invalid packets cannot block these fragments.
If an index owner has already forwarded, fragment
consistency guarantees that it forwarded the same fragment.

\emph{Timing.}
The schedule and the starting-skew bound imply
\[
\begin{aligned}
    \max_i S_i(r)+\Delta
        &\leq \min_j F_j(r),\\
    \max_i F_i(r)
        &\leq \min_j U_j(r)
         =\min_j S_j(r+1).
\end{aligned}
\]
Also, $\min_i S_i(0)\geq a_{\max}$.
Thus, all honest core messages arrive before any filtering,
and all current-round inputs are frozen before any update
or next-round send.
The prescribed boundary ordering handles equality.

\emph{Preservation of honest messages.}
We argue inductively over logical rounds.
Consider a message positive for $1$ sent by an honest
process $p_i$ at $S_i(r)$.

If $p_i$ is the source with input $1$, its preimage
distribution occurred before binary initialization.
Otherwise, positive-message causality requires earlier
accepted positive evidence.
For $r=0$, such a non-source positive transmission is
impossible.
For $r\geq1$, that evidence must have passed a filter
no later than $F_i(r-1)$.
Recovery had therefore delivered the preimage and issued
its distribution batch by that time.
Since
\[
    F_i(r-1)=S_i(r)-w\Delta,
\]
in either case the distribution time $\tau$ satisfies
\[
    \tau\leq S_i(r)-w\Delta=a_i+rB.
\]

The recovery deadline is consequently bounded by
\[
\begin{aligned}
    \max\{\tau,a_{\max}\}+2\Delta
        &\leq a_{\max}+rB+2\Delta\\
        &\leq a_{\min}+rB+(w+2)\Delta\\
        &\leq a_{\min}+rB+(2w+1)\Delta\\
        &=\min_j F_j(r),
\end{aligned}
\]
where the last inequality uses $w\geq1$.
Every honest recipient therefore obtains the preimage
before filtering, so the positive message passes.
Messages not positive for $1$ always pass.

\emph{Legal simulation.}
Fix a static adversary $\mathcal A$.
Construct a seed adversary $\mathcal A^\star$ controlling
the same fixed set of processes, and couple the executions
using the same seed randomness.

In each logical round, $\mathcal A^\star$ simulates the
wrapper's message deliveries, recovery, and filtering.
For an honest sender, the seed receives its prescribed
message, which survives filtering by the preceding argument.
For a Byzantine sender, $\mathcal A^\star$ supplies
exactly the entry passed by the wrapper, including
$\perp$ when appropriate.
This is permitted because the sender is corrupted
throughout the execution.

All filtering finishes before any seed update.
Hence, these choices use no information from future
seed updates.
Identical frozen inputs and coupled randomness produce
identical next states, outgoing messages, and outputs.
The staggered updates cause no difficulty: each update
uses only its frozen input and local seed state, and
the static adversary cannot corrupt an additional
process to inspect an intermediate state.

This constructs a single online adversary
$\mathcal A^\star$ and proves equality in distribution
of the simulated core and a legal seed execution.
The binary BB guarantees therefore apply.
Positive-output justification also ensures that every
honest output of $1$ already has a matching preimage.

\emph{Continued recovery service.}
Let $b_i$ be the physical time at which an honest process
$p_i$ completes its binary core in the always-active
execution.
The seed's termination window and the starting-skew bound
imply that every honest core completes by $b_i+wB+w\Delta < b_i+G$.

Compare this execution with the actual construction,
using the same randomness and adversarial actions until
the first honest recovery shutdown.
Up to this event, the executions coincide.
The preceding bound shows that every honest core has
already completed before that shutdown.
Thus, the bounded recovery period suffices.

Agreement, validity, and termination now follow as in
Theorem~\ref{thm:bb-extension}.

\emph{Complexity.}
The analysis follows the proof of
Theorem~\ref{thm:bb-extension}.
The first invocation is unchanged, the initial wait
contributes $w$ physical rounds, and each simulated
binary round takes $(2w+1)\Delta$.
Waiting and buffering introduce no transmissions,
and the total recovery communication, including the
additional service period, remains bounded by $D$.

The preceding coupling preserves the joint distribution
of logical-round completion time and honest communication
of the simulated binary invocation.
Thus, the same worst-case, high-probability, and
expected-cost arguments apply, replacing the factor $2$
by $2w+1$ and adding the initial wait.
This establishes the claimed delivery latency and
communication bound.
\end{proof}

\paragraph{\textbf{Adaptive adversaries}}
The static proof does not automatically extend to adaptive
corruption.
An adversary may observe information produced by an early
process's update and use it to choose which other processes
to corrupt before they update.
The simulation must reproduce both these choices and the
states revealed upon corruption.

To separate these steps, we additionally wait $w\Delta$
between updating and sending the next-round messages.
Using the conservative $(w+2)\Delta$ wait between sending
and filtering, each round consists of
\[
    \text{send}
    \;\xrightarrow{(w+2)\Delta}\;
    \text{filter}
    \;\xrightarrow{w\Delta}\;
    \text{update}
    \;\xrightarrow{w\Delta}\;
    \text{next send}.
\]
The initial $w\Delta$ wait is unchanged.
Thus, the round duration becomes $B=(3w+2)\Delta$, and
the schedule ensures
\[
\begin{aligned}
    \max_i F_i(r)&\leq\min_j U_j(r),\\
    \max_i U_i(r)&\leq\min_j S_j(r+1).
\end{aligned}
\]
Seed delivery and completion events are also postponed
until the corresponding sending step, after all mandatory
sends.
Recovery continues independently.

The additional wait does not prevent corruption during
the update interval.
Instead, it allows such corruptions to be reproduced
before the corresponding update in the seed execution.
At this point, all current-round inputs are already fixed,
and no uncorrupted process has exposed its updated state
through a message or delivery event.
Upon corrupting a process, the simulator obtains its
pre-update state.
If that process has already updated in the wrapper, the
simulator performs the same local computation using its
frozen input and the corresponding random coins, and
reveals the resulting state.
Otherwise, it reveals the pre-update state.
Thus, subsequent corruption choices can be reproduced
using the same information, without learning private
randomness of an uncorrupted process.

During the sending interval, the simulator reveals
messages to its simulated adversary in the wrapper's
order.
If a process is corrupted before its scheduled send,
the synchronous seed may already have transmitted its
prescribed packet.
This can be handled by sending an explicit $\perp$
message, or another Byzantine message, that arrives first
and determines what the recipient processes.
The original transmission is still delivered and is
not revoked.

The simulation therefore preserves the information
available to the weakly adaptive adversary.
The termination-window guarantee must also apply when
the process triggering the window is uncorrupted at
completion but is corrupted afterward.
Using the same continued-recovery rule with the new $B$,
the resulting delivery latency is
\[
    \Lat(\Pi_\kappa)
    +(3w+2)\Lat(\Pi_1)
    +O(w),
\]
with unchanged communication.
For constant $w$, the latency overhead remains constant.

\section{Conclusion}
\label{sec:conclusion}

We presented a new extension protocol for synchronous
Byzantine broadcast under a dishonest majority.
For $t<(1-\epsilon)n$, where $\epsilon>0$ is constant,
our construction extends short-input broadcast to
long inputs while preserving round complexity up to
a constant factor and adding only
$O(nL+n^2\kappa)$ communication.
We instantiated the compiler with state-of-the-art
deterministic, Monte Carlo, and Las Vegas protocols.

For sufficiently long inputs, our randomized
instantiations achieve asymptotically optimal $O(nL)$
communication together with expected $O(1)$ rounds
in the Las Vegas setting or $O(\kappa)$ rounds
in the Monte Carlo setting.
To the best of our knowledge, these are the first
dishonest-majority broadcast constructions to combine
optimal long-input communication with these round
guarantees.
In the deterministic setting, our construction removes
the additive $O(n^3)$ communication term of the previous
extension protocol while retaining optimal $O(t+1)$ rounds.

Communication optimality requires the input length
to be large enough to dominate the additive agreement
and authentication costs.
Achieving simultaneous round and communication optimality
for arbitrary input lengths remains an open question.

\bibliographystyle{IEEEtran}

\bibliography{bibliography}
\clearpage
\appendices
\section{Instantiations}
\label{sec:instantiations}

We verify the positive-compatibility requirements of our compiler
for three representative protocols: the deterministic construction
of Efron, Komatovic, and Ren~\cite{efron2026broadcast}, the
expected-constant-round construction of Wan et al.~\cite{wan2020expected},
and the Monte Carlo construction of Blum et al.~\cite{blum2023communication}.

\subsection{Deterministic Broadcast}

Efron, Komatovic, and Ren~\cite{efron2026broadcast} obtain
$O(n^2\kappa\log^4 n)$ communication and $O(t+1)$ rounds.
Their protocol follows the acceptance structure of Dolev--Strong,
but avoids repeatedly multicasting large signature collections.

\paragraph{\textbf{Protocol overview}}
Each process $p$ maintains a collection $A_p(b)$ of signed
$\langle\mathsf{accept},b\rangle$ messages for each bit $b$,
and a set $B_p$ of accepted bits.
The source initially multicasts its signed input.
A process accepts $b$ after collecting sufficiently many
accept messages, including the source's, and announces
its acceptance by multicasting its own signed accept message.
It sends its full collection in a $\mathsf{certificate}$
message only when the collection is smaller than the
current epoch's retrieval threshold
\cite[Protocol~1]{efron2026broadcast}.

Processes that have not yet accepted $b$ use
$\mathsf{Ladder}$ to retrieve missing signatures from
processes that announced acceptance of $b$.
The number of requested signatures increases gradually.
Senders compare signed requests to detect a receiver
that makes inconsistent requests to different senders.
Within $\mathsf{Ladder}$, the $\mathsf{Bisect}$ procedure
assigns different signer indices to different senders.
It repeatedly divides intervals of signer indices,
using counts supplied by the senders to determine which
signatures each sender should provide.
The receiver then requests the assigned signatures,
and the senders return them
\cite[Protocols~2--4]{efron2026broadcast}.
Acceptance and retrieval phases are grouped into epochs
to maintain $O(t+1)$ rounds.
For small $t$, the construction runs Dolev--Strong instead.

\paragraph{\textbf{Message types and support}}
The protocol has eight message types:
$\mathsf{accept}$ and $\mathsf{certificate}$ for
announcing and proving acceptance of a bit;
$\mathsf{request}$, $\mathsf{compare}$, $\mathsf{query}$,
and $\mathsf{data}$ for retrieving missing signatures
through $\mathsf{Ladder}$; and
$\mathsf{node}$ and $\mathsf{count}$ for assigning
signatures to senders through $\mathsf{Bisect}$.

The protocol retrieves signatures separately for each
bit $b\in\{0,1\}$.
We make this bit explicit in the message labels,
where it is implicit in the cited pseudocode.
We assign support $\{b\}$ to both messages carrying
signatures on $b$ and messages coordinating their retrieval,
as follows.

\begin{enumerate}
    \item \emph{Accept and certificate messages.}
    The message $\langle\mathsf{accept},b\rangle_p$
    is $p$'s signed acceptance of $b$, while
    $\langle\mathsf{certificate},b,A_p(b)\rangle$
    carries a collection of signed accept messages for $b$.
    We set
    \[
    \begin{aligned}
        \mathsf{supp}(
            \langle\mathsf{accept},b\rangle_p)
            =\{b\},\\
        \mathsf{supp}(
            \langle\mathsf{certificate},b,A_p(b)\rangle)
            &=\{b\}.
    \end{aligned}
    \]

    \item \emph{Request and compare messages.}
    A signed request
    $\mu=\langle\mathsf{request},s,j,\rho,m,d\rangle_q$
    identifies the retrieval attempt, a commitment $\rho$
    to the list of retrieval senders, the list length $m$,
    and the number $d$ of requested signatures.
    It is accompanied by a proof that the recipient
    belongs to the committed list.
    A $\langle\mathsf{compare},\mu\rangle$ message forwards
    this request to other senders for comparison.

    Although $\rho$ commits to a list of senders rather
    than to the broadcast input, these messages coordinate
    the retrieval of signatures on $b$.
    We therefore set
    \[
        \mathsf{supp}(\mathsf{request}^{(b)})
        =
        \mathsf{supp}(\mathsf{compare}^{(b)})
        =\{b\}.
    \]

    \item \emph{Query and data messages.}
    A $\mathsf{query}$ message lists the signer indices
    whose accept messages are requested.
    The corresponding $\mathsf{data}$ reply supplies
    the signed accept messages for those indices.
    Both concern signatures on the bit $b$, so
    \[
        \mathsf{supp}(\mathsf{query}^{(b)})
        =
        \mathsf{supp}(\mathsf{data}^{(b)})
        =\{b\}.
    \]

    \item \emph{Node and count messages.}
    A $\langle\mathsf{node},\sigma\rangle$ message identifies
    an interval of signer indices in the binary splitting
    tree.
    A $\langle\mathsf{count},\ell,r\rangle$ message reports
    how many signatures the sender holds for indices
    in each half of the current interval.
    These messages coordinate the assignment of signatures
    on $b$, and we set
    \[
        \mathsf{supp}(\mathsf{node}^{(b)})
        =
        \mathsf{supp}(\mathsf{count}^{(b)})
        =\{b\}.
    \]
\end{enumerate}

Here, the superscript $(b)$ denotes the bit for which
signatures are being retrieved.
The support of a compound packet is the union of the
supports of its components, and
$\mathsf{supp}(\perp)=\emptyset$.
These rules give a publicly known, efficiently computable
support function.

\begin{proposition}
\label{prop:ekr-positive}
The binary broadcast protocol of Efron et
al.~\cite{efron2026broadcast}, with default $0$,
is positive-compatible under the support function
defined above.
\end{proposition}

\begin{proof}
Recall that $\mathcal K_p$ contains all values supported
by messages previously accepted by $p$, and additionally
the source's own input if $p$ is the source.
We verify positive-message causality for each bit
$b\in\{0,1\}$ and positive-output justification for $1$.

\emph{Accept and certificate messages.}
The source may originate an accept message for its input
$b$, which belongs to its initial knowledge set.
Every other honest accept transmission requires a collection
$A_p(b)$ containing the source's signed accept message
for $b$.
The process must therefore have previously received
evidence supporting $b$, so $b\in\mathcal K_p$.
A certificate is sent only after the process has accepted
$b$ and sent its own accept message.
Since $\mathcal K_p$ only grows, this also implies
$b\in\mathcal K_p$ when the certificate is sent.

\emph{Retrieval messages.}
An honest process participates as a retrieval sender
for $b$ only after accepting $b$ and collecting the
required accept evidence.
Thus, $b\in\mathcal K_p$ before it sends any
$\mathsf{compare}$, $\mathsf{data}$, or $\mathsf{count}$
message for $b$.

An honest retrieval receiver $q$ constructs its initial
sender set $P_b$ from processes whose accept messages
for $b$ it received during the current epoch.
The sender sets used subsequently by $\mathsf{Ladder}$
only shrink.
Every $\mathsf{request}$ or $\mathsf{query}$ is addressed
to a process in such a set, and every $\mathsf{node}$
message is addressed to a virtual sender represented
by one of these processes.
Consequently, sending any of these messages implies
that $P_b\neq\emptyset$, and hence that $q$ previously
received an accept message for $b$.
Therefore, $b\in\mathcal K_q$, even if $q$ has not yet
collected enough signatures to accept the bit itself.

These cases cover all eight message types.
For every elementary message $m$ sent by an honest process
$p$, they establish
$\mathsf{supp}(m)=\{b\}\subseteq\mathcal K_p$.
Since the support of a compound packet is the union
of its components' supports, the same inclusion holds
for compound packets.

\emph{Output justification.}
A process outputs $1$ only if its accepted-bit set is
exactly $\{1\}$.
Apart from initialization by the source with input $1$,
inserting $1$ into this set requires a collection of
accept messages containing the source's signature on $1$.
This holds both during the acceptance phases and at
the final test.
Thus, an honest output of $1$ implies
$1\in\mathcal K_p$.
All other accepted-bit sets produce the default $0$,
which is exempt from output justification.

The Dolev--Strong branch satisfies the same conditions
when its default is $0$: an honest non-source signs or
forwards a bit only after receiving evidence for that bit,
and it outputs $1$ only after extracting $1$ from such
evidence.
\end{proof}

\subsection{Expected-Constant-Round Las Vegas Broadcast}

We now consider the expected-constant-round protocol of
Wan et al.~\cite{wan2020expected}.
We make one minor modification: whenever a leader would
choose a fresh random bit without commit evidence, it
instead chooses the default value $0$.

\paragraph{\textbf{Protocol overview}}
The protocol proceeds in epochs, each consisting of
three phases: \emph{Propose}, \emph{Vote}, and
\emph{Commit}.
The source leads the first epoch, and subsequent leaders
are selected randomly.
The leader proposes a bit, processes vote on the proposal,
and a process decides after collecting matching votes
from every process remaining in its trust graph.
These votes form commit evidence, which is then
disseminated to the other processes.

Messages are disseminated using $\mathsf{TrustCast}$.
Each process maintains a trust graph whose edges record
trust relations between processes.
Missing messages can trigger a signed distrust message,
causing an edge to be removed.
Evidence of equivocation causes the offending process
to be removed.
Honest processes also echo newly received well-formed
messages, including the evidence needed to update
these graphs.

\paragraph{\textbf{Message types and support}}
The protocol uses $\mathsf{prop}$, $\mathsf{vote}$,
and $\mathsf{comm}$ messages for proposals, votes,
and commit evidence.
Trust-graph maintenance additionally uses signed
$\mathsf{distrust}$ messages and equivocation evidence.
We assign support according to the bits carried by
these messages, including their nested evidence.
For a collection $E$, its support is the union of
the supports of its constituent messages.
The empty placeholder $\perp$ has empty support,
even though the protocol permits it as epoch-$0$
commit evidence.

\begin{enumerate}
    \item \emph{Proposals.}
    A message $(\mathsf{prop},e,(b,E))$ proposes
    bit $b$ in epoch $e$ and includes commit evidence
    $E$, possibly $\perp$.
    We set
    $\mathsf{supp}((\mathsf{prop},e,(b,E)))
       =\{b\}\cup\mathsf{supp}(E)$.
    For an honestly generated proposal, the evidence
    is empty or supports the proposed bit, so its
    support is $\{b\}$.

    \item \emph{Votes.}
    A message $(\mathsf{vote},e,b)$ supports the voted
    bit, so
    $\mathsf{supp}((\mathsf{vote},e,b))=\{b\}$
    for $b\in\{0,1\}$.
    A process whose leader has been removed from its
    trust graph votes $\perp$; this message has
    empty support.

    \item \emph{Commit messages.}
    A message $(\mathsf{comm},e,E)$ carries a collection
    of signed votes, and we set
    $\mathsf{supp}((\mathsf{comm},e,E))
       =\mathsf{supp}(E)$.
    Thus, commit evidence consisting of votes for $b$
    has support $\{b\}$, whereas
    $(\mathsf{comm},e,\perp)$ has empty support.

    \item \emph{Distrust and equivocation evidence.}
    A signed message
    $(\mathsf{distrust},(p,q))$ expresses $p$'s distrust
    of $q$ without carrying evidence for a bit.
    Hence,
    $\mathsf{supp}((\mathsf{distrust},(p,q)))=\emptyset$.

    Equivocation evidence $\pi=(m,m')$ consists of
    two messages signed by the same process, with
    the same type and epoch but different payloads.
    We set
    $\mathsf{supp}(\pi)
       =\mathsf{supp}(m)\cup\mathsf{supp}(m')$.
\end{enumerate}

Echoing preserves the support of the echoed message,
and a compound packet has the union of its components'
supports.

Since the modification permits a fresh proposal of $0$,
we verify the one-sided requirements used by our compiler
through
$\mathsf{supp}_1(m)=\mathsf{supp}(m)\cap\{1\}$.
Thus, a packet is positive for $1$ exactly when it
contains evidence supporting $1$.

\begin{proposition}
\label{prop:wan-positive}
The modified static broadcast protocol of Wan et al., with $0$
treated as the default, is positive-compatible under
$\mathsf{supp}_1$.
\end{proposition}

\begin{proof}
We verify positive-message causality and
positive-output justification for $1$.
Throughout the proof, support is evaluated using
$\mathsf{supp}_1$.

\emph{Proposals.}
The source may propose its input $1$ in the first epoch.
Every other honest proposal of $1$ requires nonempty
commit evidence for $1$, since an unsupported proposal
now chooses $0$.
Such evidence consists of previously obtained signed votes.
A received vote for $1$ already supplies positive evidence.
If the collection includes the process's own vote,
that vote was generated only after receiving a proposal
for~$1$, unless the process is the original source
with input $1$.
Consequently, every honest positive proposal satisfies
$1\in\mathcal K_p$.

\emph{Votes and commit messages.}
An honest process votes for $1$ only after
$\mathsf{TrustCast}$ delivers a proposal for $1$.
It therefore has $1\in\mathcal K_p$ before voting.
An honest nonempty commit message contains matching
votes for its committed bit.
If that bit is $1$, the received votes or the earlier
proposal justifying its own vote provide the required
positive evidence.
Votes for $0$ or $\perp$, and empty commit messages,
have empty support under $\mathsf{supp}_1$.

\emph{Graph messages and echoes.}
A bare distrust message has empty support and therefore
satisfies message causality automatically.
An honest process constructs or forwards equivocation
evidence only after obtaining its constituent messages.
Every bit supported by that evidence has therefore
already been observed.
Likewise, echoing copies an already received message
and cannot introduce new support.
These arguments also apply to compound packets.
Thus, every honest outgoing message $m$ satisfies
$\mathsf{supp}_1(m)\subseteq\mathcal K_p$.

\emph{Output justification.}
An honest process outputs $1$ only after collecting
matching votes for $1$ from every process remaining
in its trust graph.
These votes provide positive evidence, including the
same justification for its own vote as above.
Hence, an output of $1$ implies $1\in\mathcal K_p$.
The termination procedure uses nonempty commit evidence
and does not introduce a new bit.
\end{proof}

\subsection{Monte Carlo Broadcast}

We now consider the statically secure
$\mathsf{Flood\mbox{-}BC}$ protocol of
Blum et al.~\cite{blum2023communication}.

\paragraph{\textbf{Protocol overview}}
The protocol follows the classical Dolev--Strong approach,
with several modifications to reduce communication.
The main idea is to execute Dolev--Strong using a small,
randomly selected committee, but not as a black box:
all processes participate in disseminating protocol messages.
Only the source and committee members contribute signatures
on the broadcast bit, while other processes help forward
these messages.
Moreover, instead of all-to-all communication, the protocol
uses a flooding mechanism over a sparse random graph,
significantly reducing communication.

A message of type $T_{b,r}$ contains a bit $b$ and
at least $r$ valid signatures on $b$ from distinct
processes, including the source and $r-1$ committee members.
Initially, the source distributes a message of type $T_{b,1}$.
The protocol proceeds in stages, each consisting of two parts:
first, processes receiving a message of type $T_{b,r}$
propagate it using $\mathsf{Flood}$; second, committee
members may add their signatures to form and propagate
messages of type $T_{b,r+1}$.
Each process $p_i$ maintains a set $\mathsf{Ext}_i$ of
extracted bits, initially empty, and adds $b$ upon
receiving a valid message of type $T_{b,r}$.
At termination, it outputs the unique element of
$\mathsf{Ext}_i$ if $|\mathsf{Ext}_i|=1$, or the default
value $0$ otherwise.

\paragraph{\textbf{Message types and support}}
The source's initial message, the messages extended
by committee members, and the messages relayed by
$\mathsf{Flood}$ all have the same form:
a bit $b$ accompanied by a collection $\Sigma$ of
signatures on that bit.
We naturally set the support of such a message
$m=(b,\Sigma)$ to $\mathsf{supp}(m)=\{b\}$.

\begin{proposition}
\label{prop:flood-positive}
The binary broadcast protocol of
Blum et al.~\cite{blum2023communication}, with default $0$, 
is positive-compatible under the support function
defined above.
\end{proposition}

\begin{proof}
We verify positive-message causality for each bit
$b\in\{0,1\}$ and positive-output justification for $1$.

\emph{Initial transmission.}
The source's initial message supports its own input
$b_s$, which belongs to $\mathcal K_s$ by definition.
No other process originates a signed-bit message
during initialization.

\emph{Signature extension.}
An honest committee member adds its signature on $b$
only after receiving a type-$T_{b,r}$ message.
That received message has support $\{b\}$, so
$b\in\mathcal K_i$ before the new message is generated.
The extended message still supports only $b$.
Therefore, its support is contained in $\mathcal K_i$.

\emph{Flooding.}
A process supplies a message to $\mathsf{Flood}$
either by selecting a previously received message
or by extending one as above.
In either case, it already has $b\in\mathcal K_i$
before the initial flooding transmission.
Subsequent forwarding steps send a message received
in an earlier flooding round, without changing its bit
or signatures.
These transmissions therefore also satisfy
$\mathsf{supp}(m)\subseteq\mathcal K_i$.

\emph{Output justification.}
A process outputs $1$ only when
$\mathsf{Ext}_i=\{1\}$.
The set is initially empty, and the protocol adds
$1$ only after receiving a type-$T_{1,r}$ message.
Thus, an honest output of $1$ implies
$1\in\mathcal K_i$.
All other extracted-bit sets produce $0$, which is
the default and is exempt from output justification.
\end{proof}

\end{document}